\documentclass{article}
\usepackage{tikz}
\usetikzlibrary{arrows.meta,positioning,calc}
\usepackage{spconf,amsmath,amssymb,graphicx,hyperref,booktabs,array,balance}
\hypersetup{hidelinks}
\newcommand{\ind}{\mathbf{1}}
\title{Modality-Decoupled Activation Steering for Hallucination Reduction in Audio-Visual Large Language Models}
\name{Ziqi Zhou$^{\star}$ \qquad Yuxin Guo$^{\star}$ \qquad Zengrui Jin \qquad Guangzhi Sun \qquad Chao Zhang$^{\dagger}$}
\address{Department of Electronic Engineering, Tsinghua University, Beijing, China\\
$^{\star}$Equal contribution. $^{\dagger}$Corresponding author: cz277@tsinghua.edu.cn}
\begin{document}
\ninept
\maketitle
\begin{abstract}
Hallucination remains a critical challenge in audio-visual large language models (avLLMs). Existing activation steering methods typically employ a single correction vector, which cannot distinguish between hallucinations originating from the visual modality and those originating from the auditory modality. In this paper, a Modality-Decoupled Activation Steering (MDAS) framework is proposed for hallucination reduction. MDAS computes steering vectors for audio and visual modalities separated, using a reference-free pseudo-pair construction procedure based on SelfCheckGPT. Moreover, MDAS adopts a layer-specific weighted combination at inference time to apply steering vectors of different modalities at different layers with different strengths based on the modality bias of each input sample. Experiments were performed across both question-answering and open-ended description tasks on AVHBench and DVDBench, respectively. Results showed consistent improvements with MDAS over single-vector steering baselines across all tasks and evaluation metrics. In particular, MDAS achieved a 13\% relative improvement on DVDBench description tasks when checked against the reference description compared to the single-vector baseline.\footnote{Code at \url{https://anonymous.4open.science/r/MDAS-avLLM-4D60/}.}

\end{abstract}
\begin{keywords}
activation steering, multimodal hallucination, audio-visual models, self-check, modality fusion
\end{keywords}
%
\section{Introduction}
Audio-visual large language models (avLLMs) extend large language models with complementary visual and acoustic information, enabling applications such as video understanding, dialogue analysis, speech-aware reasoning, and audio-visual captioning \cite{videollama,vsal1}. Despite their strong multimodal capabilities, avLLMs remain susceptible to hallucination, generating content that is unsupported by the observed video or audio. Such errors are particularly problematic in the audio-visual setting because they can arise from different sources. Recent benchmarks such as AVHBench \cite{avh} and DVDbench \cite{dorca} demonstrate that these failures occur in both cross-modal question answering and open-ended audio-visual description. Consequently, reducing hallucination in avLLMs requires not only improving overall factuality, but also controlling how evidence from different modalities influences generation.

Existing hallucination-mitigation approaches mainly intervene either via contrastive decoding, which usually requires a copy of the perturbed input \cite{vcd,avcd,opera}, or activation steering \cite{casal}. Activation steering is particularly attractive because it can modify model behavior at inference time without updating the backbone parameters or multiple passes of the inputs. However, audio- and visual-related hallucinations may not occupy the same representation direction, nor respond optimally to the same intervention strength and layer, motivating us to decouple steering vectors for each modality. Moreover, constructing reliable contrast pairs commonly requires some form of supervision or reference signal, which limits the practicality of steering when manually annotated references are unavailable.

To address both gaps, we propose Modality-Decoupled Activation Steering (MDAS), a parameter-free inference-time framework that learns and applies separate steering directions for visual- and audio-related hallucinations. MDAS produces contrastive activation pairs through hallucination rate estimated from SelfCheckGPT score without requiring reference captions or human hallucination annotations. Modality-specific steering directions are then extracted from these pairs using pairwise PCA and injected into selected layers with independently calibrated strengths. This formulation allows visual and audio corrections to act at different layers and magnitudes, rather than forcing both error types into a single shared intervention.

Our main contributions are threefold: (1) we formulate audio-visual hallucination mitigation as a modality-decoupled activation-steering problem and introduce separate visual and audio correction directions; (2) we develop a reference-free pseudo-pair construction procedure based on SelfCheckGPT scores, enabling modality-specific steering directions to be learned without human hallucination labels or reference captions; and (3) we introduce layer-specific, independently weighted fusion of the two directions and demonstrate its effectiveness on both question-answering and open-ended description tasks. As a result, MDAS achieved a 10\% relative improvement on DVDBench description tasks when checked against the reference description compared to the single-vector baseline.


\begin{figure*}[t]
    \centering
    \includegraphics[width=0.95\linewidth]{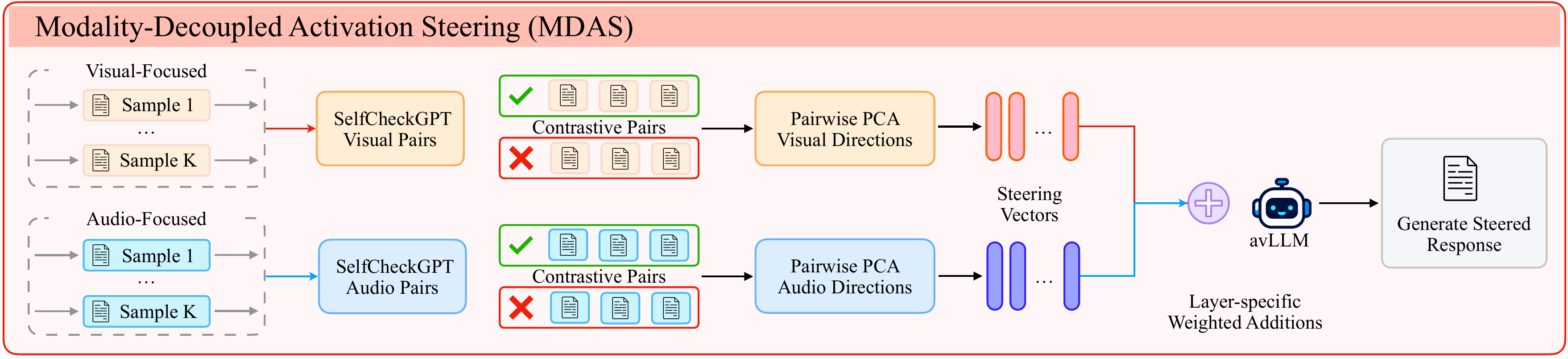}
    \caption{Illustration of the MDAS pipeline. Visual- and audio-focused sample responses are first generated separately under different prompts, followed by computing SelfCheckGPT scores to obtain contrastive pairs. Steering vectors for each modality are extracted from those pairs and are then applied to the avLLM activation space with layer-specific weights.}
    \label{fig:framework}
\end{figure*}

\section{Related Work}
\label{sec:related}
\textbf{Multimodal models.} LLaVA~\cite{llava} and InstructBLIP~\cite{instructblip} establish visual instruction-following systems, while Video-ChatGPT~\cite{vcgpt} extends visual-language interaction to videos. Audio-visual processing is supported by Video-LLaMA~\cite{videollama} and VideoLLaMA 2~\cite{vllama2}. Audio and audio-visual systems~\cite{salmonnaudio,vsal1,salmonn} support hearing, video understanding, and captioning. Gemini~\cite{gemini} and Qwen-2.5-Omini-3B~\cite{qwen} provide broader multimodal capabilities, whereas Qwen2.5-VL~\cite{qwen25vl} is a vision-language counterpart. These models differ in input pathways and fusion mechanisms; vision-language models should not all be treated as audio-visual architectures.

\textbf{Hallucination evaluation and mitigation.} CHAIR~\cite{chair} evaluates object hallucination in image captions; POPE~\cite{pope}, HallusionBench~\cite{hallusion}, and AMBER~\cite{amber} probe object existence, visual reasoning, and multiple hallucination dimensions. MMHal-Bench originates in factually augmented RLHF~\cite{mmhal}. AVHBench~\cite{avh} addresses cross-modal hallucination and DVDbench~\cite{dorca} evaluates who spoke what and when. Visual contrastive decoding~\cite{vcd} and AVCD~\cite{avcd} contrast outputs under perturbed visual or multimodal evidence. OPERA~\cite{opera} instead uses an over-trust logit penalty and retrospection-allocation during decoding.

\textbf{Steering and consistency.} Work on representation engineering~\cite{repeng}, Activation Addition~\cite{actadd}, Inference-Time Intervention~\cite{iti}, and Contrastive Activation Addition (CAA)~\cite{caa} control generation through internal representations. CAA averages paired activation differences, whereas CASAL~\cite{casal} amortizes steering into model weights and includes both text and vision-language experiments. SelfCheckGPT~\cite{selfcheck} motivates using sampled-response agreement without an external factual database. DoLa~\cite{dola} and contrastive decoding~\cite{cd} operate on output distributions; TruthfulQA~\cite{truthfulqa} provides a complementary text-factuality benchmark. Our distinction is modality-specific, self-generated pair construction, not a claim that all prior steering requires pair labels or supports only one direction.

\section{Methodology}
\label{sec:method}
The entire MDAS framework is shown in Fig. \ref{fig:framework}, which comprises three stages: (1) constructing positive and negative pairs for audio-visual modality separately based on SelfCheckGPT score, (2). extracting steering vectors, and, (3). layer-specific weighted additions to the avLLM activation space.

\subsection{Expected Hallucination Rate for Pair Construction}
The SelfCheckGPT score is computed following \cite{selfcheck}. For each video input $X$, $K$ responses are sampled under an audio-focused prompt and, separately, another $K$ responses are sampled under a visual-focused prompt. Every response is decomposed into atomic statements. For a statement $s_i$ in response $Y_i$, a frozen DeBERTa-v3 NLI scorer~\cite{deberta} checks $s$ against each peer response $Y_k$, $k\neq i$, producing a score $f(Y_k,s)\in[0,1]$ representing the likelihood of the peer response supporting the statement. The hallucination rate for response $Y_i$ is shown in Eqn. \eqref{eq:hallucination_rate}
\begin{equation}
Q(Y_i)=\frac{1}{(K-1)|Y_i|}\sum_{s_i\in Y_i}\sum_{k\neq i} f(Y_k,s_i),
\label{eq:hallucination_rate}
\end{equation}
High $Q(Y_i)$ indicates responses that are consistent with others, and low $Q(Y_i)$ indicates contradicted or unsupported ones. 
Computing $q$ separately on the two response sets yields modality-specific rates $Q_a$ and $Q_v$. Within each set, statements above a high-rate quantile form a pseudo-positive response group and those below a low-rate quantile form a pseudo-negative response group: a pair shares one prompt prefix and differs only at the selected responses. This way, pair construction does not require reference captions or human annotations; we use consistency as the selection signal to get contrastive activation pairs to extract steering vectors.

\begin{table*}[t]
\centering\fontsize{9}{10}\selectfont\setlength{\tabcolsep}{15pt}
\caption{AVHBench results using MDAS. VCD/AVCD are tuned on the same grid and report their best setting. \textbf{MDAS} uses the standard weighting mechanism, and MDAS (input-dependent) uses the input-dependent rule in Eq.~(\ref{eq:fuse}).}
\vspace{0.2cm}
\label{tab:avh}
\begin{tabular}{lrrrrrr}\toprule
&\multicolumn{2}{c}{AVH ($N=418$)}&\multicolumn{2}{c}{VAH ($N=851$)}&\multicolumn{2}{c}{AVH+VAH ($N=1269$)}\\
Configuration & Acc.$\uparrow$ & FDR$\downarrow$ & Acc.$\uparrow$ & FDR$\downarrow$ & Acc.$\uparrow$ & FDR$\downarrow$\\\midrule
Unsteered & 78.95 & 31.67 & 68.74 & 54.92 & 72.10 & 47.30 \\
VCD~\cite{vcd} & 79.67 & 41.01 & 52.05 & 67.38 & 61.14 & 59.96 \\
AVCD~\cite{avcd} & 80.39 & 37.91 & 61.80 & 61.86 & 67.92 & 53.83 \\
Visual single vector & 79.67 & 29.20 & 70.04 & 53.20 & 73.21 & 45.30 \\
Audio single vector & 79.43 & 29.46 & 70.15 & 53.03 & 73.20 & 45.20 \\
\midrule
\textbf{MDAS} & \textbf{79.67} & \textbf{21.69} & {71.92} & {48.51} & {74.47} & {39.70} \\
\textbf{MDAS} (input-dependent) & 79.67 & 26.73 & \textbf{72.97} & \textbf{40.00} & \textbf{75.18} & \textbf{34.40} \\
\bottomrule
\end{tabular}
\end{table*}

\begin{table*}[t]
\centering\fontsize{9}{10}\selectfont\setlength{\tabcolsep}{12pt}
\caption{Main DVDbench results using MDAS with standard weighting. Each row uses a fixed configuration. Transcription and sample-based metrics are described in Section \ref{sec:setup2} in detail. Multi-layer results apply the layer-specific weighting mechanism to a single modality.}
\vspace{0.2cm}
\label{tab:dvd}
\begin{tabular}{lrrrrr}\toprule
Method & Speaker accuracy$\uparrow$ & Insertion rate$\downarrow$ & 
Temporal IoU$\uparrow$ & SSC $\uparrow$ & SRC $\uparrow$\\\midrule
Unsteered model & 37.97 & 18.50 & 3.55 & 42.86 & 36.91\\
Visual single-vector & 38.04 & 17.69 & 3.47 & 42.91 & 37.16\\
Audio single-vector & 38.28 & 18.34 & 3.33 & 43.55 & 37.43\\
Visual multi-layer & 38.25 & 16.46 & 3.78 & 42.17 & 37.59\\
Audio multi-layer & 39.15 & 16.50 & 3.54 & 44.02 & 37.40\\
\midrule
\textbf{MDAS} & \textbf{40.29} & \textbf{15.95} & \textbf{3.79} & \textbf{45.69} & \textbf{41.69}\\
\bottomrule
\end{tabular}
\end{table*}

\subsection{Modality Steering Directions}
Extracting a steering direction from contrastive activation pairs follows the standard Contrastive Activation Addition procedure. Let $\mathbf h_{l,n}^{+}$ and $\mathbf h_{l,n}^{-}$ denote the final-continuation-token representations of the positive and negative continuation of pair $n$ at layer $l$, with pairwise difference $\boldsymbol\delta_{l,n}=\mathbf h_{l,n}^{-}-\mathbf h_{l,n}^{+}$. Pairwise PCA extracts the leading mode of these differences:
\begin{equation}
\mathbf C_l=\left\langle(\boldsymbol\delta_{l,n}-\bar{\boldsymbol\delta}_l)
(\boldsymbol\delta_{l,n}-\bar{\boldsymbol\delta}_l)^\top\right\rangle_n.
\end{equation}
After aligning the leading eigenvector $\mathbf u_l$ toward the hallucinated cluster, the unit-norm steering direction is $\mathbf s_l=-\mathbf u_l$, pointing from hallucinated toward peer-consistent activations. Running this standard step separately on the audio and visual pair sets yields per-layer directions $\mathbf s_l^a$ and $\mathbf s_l^v$. This step is modality-symmetric, whereas the extracted vectors may have different effects at different layers for different modalities, motivating a layer-specific weight assignment.

\subsection{Layer-Specific Weighted Addition}
At inference, we inject audio and visual steering vectors into selected layers with independently controlled, layer-specific intensities. At layer $l$, the hidden state is steered as
\begin{equation}
\tilde{\mathbf h}_l=\mathbf h_l+\alpha_a(l)\,\mathbf s_l^a+\alpha_v(l)\,\mathbf s_l^v,\label{eq:fuse}
\end{equation}
where the layer-specific coefficients are
\begin{equation}
\alpha_a(l)=u_a\,\ind[l\in\mathcal L_a],\qquad
\alpha_v(l)=u_v\,\ind[l\in\mathcal L_v],
\end{equation}
with $\mathcal L_a,\mathcal L_v$ the group of injection layers, $u_a,u_v$ the modality base strengths, and $\ind(\cdot)$ the indicator function. Per-layer coefficients allow different strengths for different layers\footnote{To reduce the search space, we steer 4 consecutive layers.}, which a single shared correction vector cannot express.

\textbf{Choosing the weights.} On a small development set, we separately find the best combination of layer group and intensity $(\mathcal L_a, u_a)$ and $(\mathcal L_v, u_v)$ for audio and visual respectively. Grid-search is performed to minimize a proxy metric which is one of the evaluation metrics, accuracy for question-answering tasks and check against reference caption for the open-ended generation task. The chosen configuration is directly applied to the test set.

\textbf{Input-dependent weighting.} Under question-answering setups, we could estimate whether the question is focusing on audio or visual aspects, and apply input-dependent weighting. Specifically, assuming the audio conditional direction $\mathbf{d}_{a,l}$ is given by the average of $\mathbf{h}_l$ across all audio-focused questions, the weight $w$ is given by
\begin{equation}
w=\operatorname{clip}\!\left(\frac{g-\tau_-}{\tau_+-\tau_-},0,1\right),\quad g=\cos(\mathbf h_t,\mathbf d_{a, l}),
\end{equation}
where $\tau_-,\tau_+$ are lower and upper thresholds on $g$; the clip linearly maps $g\in[\tau_-,\tau_+]$ to $w\in[0,1]$ and saturates outside this interval. Finally, $w$ and $1-w$ are multiplied to $\alpha_a$ and $\alpha_v$ respectively.

\section{Experimental Setup}
\subsection{Model and Configuration}
All experiments use Qwen-2.5-Omni-3B~\cite{qwen}. For pair construction, each video is sampled 10 times under audio- and visual-focused prompts via nucleus sampling (\(T{=}1.0\), \(p{=}0.95\)). A frozen DeBERTa-v3-large-MNLI scorer~\cite{deberta} is used for SelfCheckGPT scores. We use a development set of 200 videos for AVHBench and 1k videos from DVDBench train split, which are all excluded from our test sets. For each video, the two highest- and two lowest-consistency sentences form positive and negative pairs. On AVHBench, we apply visual steering vector with a base intensity $u_a$ of 2.0 on layer 25 to 28, and audio steering vector with $u_v 3.0$ on layers 24 to 27, respectively. On DVDBench, due to the difference in video styles, we use $u_a=0.5, u_v=1.0$ at layers 18 to 21.


\subsection{Datasets and Metrics}
\label{sec:setup2}
We evaluate steering effect on two benchmarks, AVHBench~\cite{avh} as a question-answering task and DVDbench~\cite{dorca} as a description task.
AVHBench contains 418 audio-driven video hallucination (AVH) questions and 851 video-driven audio hallucination (VAH) questions. 
In addition to accuracy, we report the false discovery rate (FDR), where $\mathrm{TP}_t$, and $\mathrm{FP}_t$ denote true-positive counts and false-positive counts, and $t\in\{\text{AVH, VAH}\}$. 
\begin{equation}
    \text{FDR} = 1-\mathrm{Precision}
=\frac{\sum_t\mathrm{FP}_t}{\sum_t(\mathrm{TP}_t+\mathrm{FP}_t)}
\end{equation}
For DVDbench, following \cite{dorca}, audio hallucination evaluation reports speaker accuracy, temporal IoU, and insertion rate $\mathrm{InsRate}=I/N$, where $I$ is the number of inserted words obtained by word-level edit alignment and $N$ is the reference-word count. Insertion rate directly quantifies fabricated speech. 

In addition, we introduce response-level consistency metrics, including self-self consistency (SSC) and self-reference consistency (SRC). First, 20 responses per video are generated. To compute SSC, we combine 20 responses into $20\times19=380$ pairs, and for each pair, we compute the fraction of facts in the first response that are supported by the second response. SSC is thus the average of these fractions across 380 pairs. For SRC, we perform 20 response-reference checks and average across 20 responses the fraction of facts that are supported by the reference provided by DVDBench.

\subsection{Baselines}
We compare MDAS against three different baselines, including (i) the unsteered model; (ii) single-vector steering with either the visual or the audio direction alone; and (iii) two contrastive-decoding baselines. Visual Contrastive Decoding (VCD)~\cite{vcd} subtracts, at the first answer token, the logits produced under a noisy visual input from the clean logits; Audio-Visual Contrastive Decoding (AVCD)~\cite{avcd} performs the analogous contrast over masked visual and masked audio streams. Both contrastive methods tune their contrast strength on the same grid and report the best setting. Single-layer and multi-vector ablations are reported in Tables~\ref{tab:avh} and~\ref{tab:dvd}.

\begin{figure*}[t]
    \centering
    \includegraphics[width=0.9\linewidth]{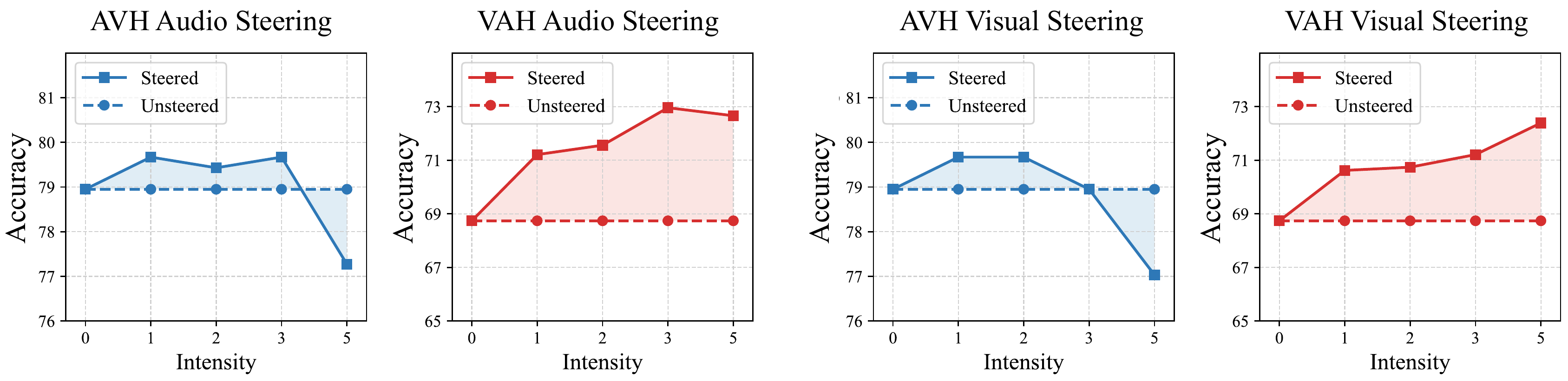}
    \vspace{-0.5cm}
    \caption{The variation of accuracy under different intensity using audio and visual steering vectors on AVHBench. Audio steering refers to varying the intensity of the audio steering vectors on the selected layers, and vice versa for video steering.}
    \label{fig:intensity}
\end{figure*}

\section{Results}
\subsection{AVHBench Results}
We start with the performance of MDAS on question-answering tasks, with results on AVHBench shown in Table~\ref {tab:avh}.
As shown in the table, modality fusion improves overall accuracy and FDR compared with audio- or visual-only single-vector baselines, as well as VCD and AVCD baselines. Both single-vector steering achieved better performance than the unsteered baseline. However, VCD and AVCD improve accuracy on the AVH split, but reduce the accuracy on the VAH split and degrade FDR on both tasks.

MDAS instead further improves the overall accuracy and FDR, suggesting that modality-specific corrections offer a more favorable balance for this benchmark.
As a result, compared to unsteered baseline, MDAS with the standard weighting mechanism improved the overall accuracy by an absolute increase of 2.37\%, and reduces the FDR by an absolute 7.60\%.
The input-dependent dynamic weighting mechanism has a more salient benefit in the VAH split and achieves the strongest combined results, which leads to an absolute increase of 3.08\% in overall accuracy and an absolute reduction of 12.90\% in FDR. 
These complementary operating points show the value of controlling the audio and visual contributions separately and adapting their balance to the input. 

In addition, Fig. \ref{fig:intensity} show the effect by varying the intensity of either audio or video steering vector, while maintaining the other one constant. The change in intensity have effects on both AVH and VAH splits, and for both audio and visual steering vectors, demonstrating the contribution from each modality-specific steering.





\subsection{DVDbench Results}
Table~\ref{tab:dvd} shows that MDAS consistently improves performance across all five metrics. Compared with the unsteered model, MDAS increases speaker accuracy from 37.97\% to 40.29\% (+6.11\% relative), reduces insertion rate from 18.50\% to 15.95\%. The gains also extend to description quality. SSC increases from 42.86\% to 45.69\%, while SRC reaches 41.69\%, a 13\% relative improvement over the unsteered baseline and 12\% relative to the stronger single-vector baseline. These results indicate that the proposed steering improves both transcription-related performance and the consistency and reference support of generated descriptions.

\begin{figure}[ht]
    \centering
    \includegraphics[width=0.95\linewidth]{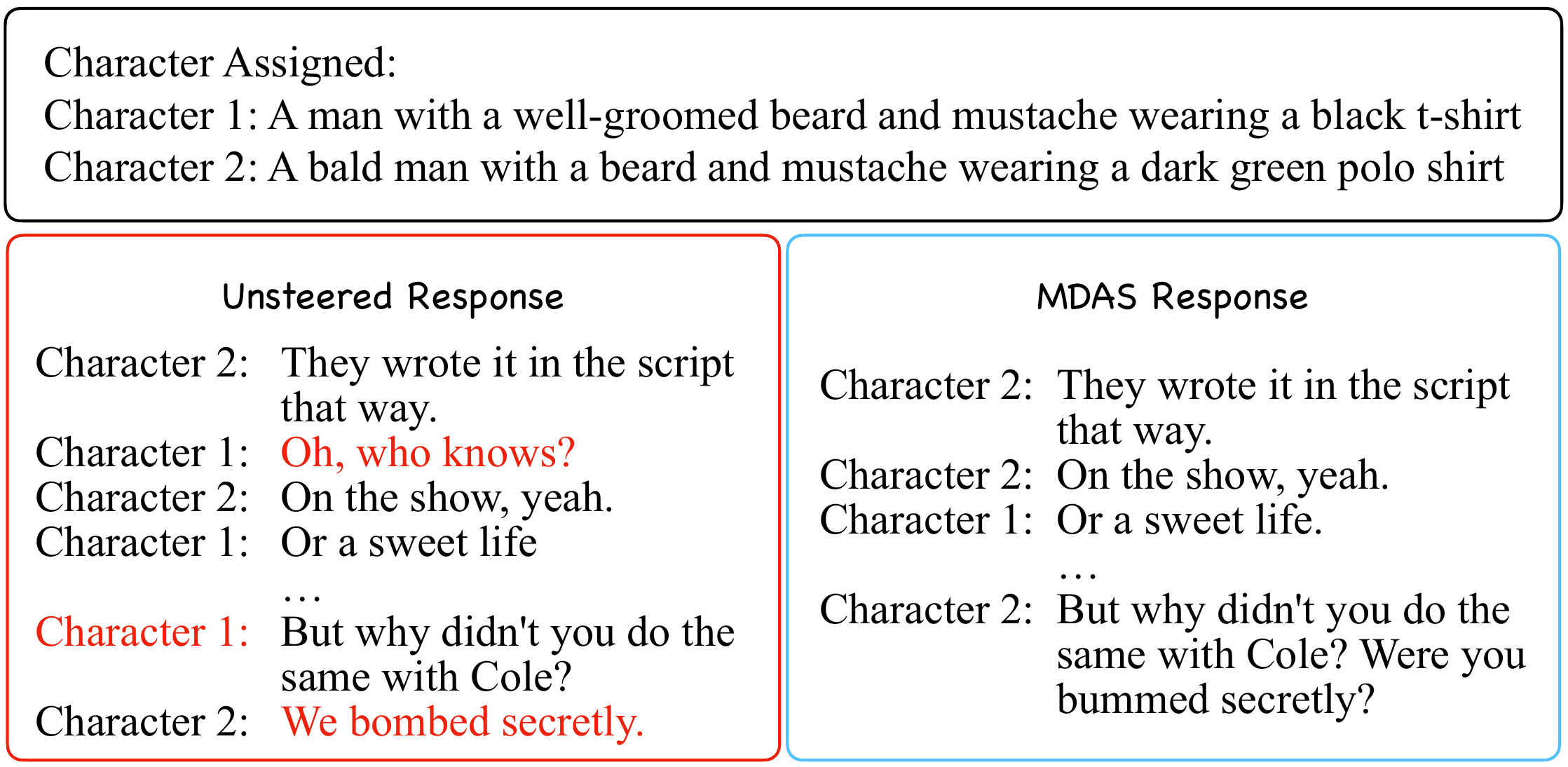}
    \caption{Case study for audio-visual hallucination reduction in DVDBench detailed caption task. Both responses have the same defined characters in the scene. The hallucinated contents are highlighted in red, including non-existing utterance and non-existing speaker turn.}
    \label{fig:casestudy}
\end{figure}

The baseline comparisons further highlight the benefit of combining audio and visual steering rather than extending either modality alone. Multi-layer injection improves insertion rate for both modalities, but its effect on the remaining metrics is inconsistent: for example, visual multi-layer steering improves temporal IoU and SRC while slightly reducing SSC, whereas audio multi-layer steering achieves stronger SSC but lower temporal IoU and SRC than its single-vector counterpart. In contrast, MDAS achieves the best value on every reported metric, suggesting that the audio and visual directions provide complementary corrections that cannot be recovered simply by applying a single modality across more layers. To better understand how such steering improve audio-visual hallucination in open-ended generation tasks, we provide an example in Fig. \ref{fig:casestudy}, where non-existing utterances and non-existing speaker turns are highlighted in the unsteered model response.

Overall, the results support jointly balancing the two modality directions within a shared static configuration. The improvement is not confined to a single metric or task property. MDAS simultaneously strengthens speaker attribution, suppresses insertions, improves temporal alignment, and produces descriptions that are both more self-consistent and better supported by the reference. This broad improvement suggests that effective steering depends not only on where a direction is injected, but also on coordinating complementary audio and visual information.





\section{Conclusion}
This paper proposes MDAS, a modality-decoupled steering framework for hallucination reduction. MDAS combines a reference-free pseudo-pair construction mechanism with independently calibrated visual and audio steering vectors to achieve dedicated steering for hallucinations induced by each specific modality. Experimental results across both question-answering and open-ended generation tasks on AVHBench and DVDBEnch showed consistent improvements using MDAS compared to the unsteered model, single vector baselines as well as prior reduction methods such as VCD and AVCD. In particular, a 13\% relative increase in reference claim support is achieved over the unsteered model. 


\clearpage
\balance

\end{document}